%% file: main.tex
\pdfoutput=1
\documentclass[10pt,journal]{IEEEtran}
\usepackage{amsmath,amssymb,booktabs,graphicx,url}
\usepackage{cite}
\usepackage{float}
\usepackage[hidelinks]{hyperref}
\usepackage{algorithm,algpseudocode}
\newtheorem{theorem}{Theorem}
\newtheorem{lemma}{Lemma}
\newtheorem{corollary}{Corollary}
\graphicspath{{figures/}}
\title{Minimum-FIFO Scheduling and Shared Twiddle
Generation in MDC NTTs}
\input{authors}
\author{\large\AuthorNames\\[4pt]{\small\Affiliations}\\[1pt]{\small\ttfamily\ContactEmail}}
\hypersetup{pdfauthor={\AuthorMetadata},
  pdftitle={Minimum-FIFO Scheduling and Shared Twiddle Generation in MDC NTTs}}
\begin{document}
\maketitle
\input{sections/00_abstract}
\input{sections/01_introduction}
\input{sections/02_background_model}
\input{sections/03_unified_method}
\input{sections/04_twiddle_projection}

\input{sections/05_architecture}
\input{sections/06_evaluation}
\input{sections/07_conclusion}
\IEEEtriggeratref{8}
\bibliographystyle{IEEEtran}
\bibliography{references}
\end{document}

%% file: authors.tex
\newcommand{\AuthorNames}{Yunjie Li, Jianfei Wang, Chen Yang}
\newcommand{\Affiliations}{School of Microelectronics, Xi'an Jiaotong University, Xi'an, China}
\newcommand{\ContactEmail}{yunli@stu.xjtu.edu.cn}
\newcommand{\AuthorMetadata}{Yunjie Li, Jianfei Wang, Chen Yang}

%% file: sections/00_abstract.tex
\begin{abstract}
A pipelined number theoretic transform (NTT) can meet
the same input and output specifications with several schedules
that use the minimum internal FIFO storage. These schedules
can differ in how many twiddles they require per cycle.
In an eight-path, $2^{17}$-point NTT with bit-reversed
input and output, the last four stages can require as few as
8 twiddle streams in total or as many as 16. We present a
scheduling algorithm for radix-2 multipath delay commutator
(MDC) NTTs that maximizes twiddle sharing. Given an
input bit order and a fixed butterfly pairing sequence, we
derive the minimum internal FIFO storage and characterize
all output layouts attainable at that cost. For each layout,
we construct a schedule that minimizes the number of distinct
twiddles requested per cycle at every stage simultaneously.
For any target bit order, we also derive the minimum output
reordering cost as a function of how many final stages must
attain maximum sharing. The algorithm constructs the
stage layouts in $O(\log^2 N)$ time. These layouts also determine
the seeds and shared update factors for online twiddle generation.
Exhaustive checks cover 682,552 interface pairs up to 64 points.
Nine 60-bit FPGA cores reach 275--450 MHz after routing. At
$N=2^{17}$, the eight-path core reduces the area--time and
area--cycle products by 66.3\% and 46.1\%, respectively, relative
to the best listed prior result for each metric at this size.
\end{abstract}


%% file: sections/01_introduction.tex
\section{Introduction}
\label{sec:introduction}

The number theoretic transform (NTT) accelerates polynomial
multiplication in fully homomorphic encryption \cite{cheon2019fullrns},
post-quantum cryptography \cite{bos2018kyber,ducas2018dilithium},
and zero-knowledge proof systems \cite{zhang2021pipezk}. By
converting convolution into pointwise multiplication, it reduces
the cost from $O(N^2)$ for direct convolution to $O(N\log N)$.
To increase throughput, iterative cores add parallel butterfly
units (BFUs), requiring more memory bandwidth and more complex
interconnects \cite{mert2022flexible,su2022multicore}. Pipelined
cores unroll the stages and pass data between successive BFU
arrays through local permutation circuits
\cite{hirner2024proteus,zhang2025bsr,wang2025gpma}.

For independent transforms, replicating narrow pipelines and
widening a single pipeline can deliver the same number of
coefficients per cycle
\cite{yang2022nttgen,hirner2024proteus} at very different storage
costs. In a radix-2 multipath delay commutator (MDC) core,
FIFOs and multiplexers (MUXes) deliver each operand pair to
the same BFU in the same cycle. Replication duplicates these
circuits. To process $P$ coefficients per cycle, $P/2$ two-path
cores need at least $P(N-2)/2$ FIFO words in total. With a suitable
input order, a single $P$-path core needs only $N-P$
\cite{garrido2021optimum}. For $N=1024$ and $P=8$, the respective
costs are 4,088 and 1,016 words.

Each coefficient index bit identifies either a lane within a
cycle or a cycle within a frame. Interstage permutations change
the positions of these bits. When the most significant bit,
which selects the first butterfly pairs, occupies a lane position,
the bit-dimension approach of Garrido \emph{et al.}
\cite{garrido2021optimum,garrido2019bitdimension} attains the
$N-P$ bound. For the 1024-point, eight-path case, Garrido and
Paz \cite{garrido2021optimum} count about $8.05\times10^9$
MDC FFT architectures minimizing both delays and MUXes across
the input orders considered. They also exploit data ordering to
simplify FFT rotators \cite{garrido2023dcis}.

In polynomial multiplication, matching the forward and inverse
NTT (INTT) interfaces allows the pointwise products to feed
the INTT directly. Zhang \emph{et al.} \cite{zhang2025bsr} use
binary subscript representation (BSR) to relate index evolution
to twiddle distribution. Their RR algorithm preserves bit-reversed
input and output in both directions without internal rerouting.

Fixing both interfaces still leaves a choice of internal data
orders. Reordering butterflies within a stage preserves the
set of twiddles but changes which ones are needed in the same
cycle. Consider again the 1024-point, eight-path core. Each
stage has four BFUs.
Those using the same twiddle in a cycle form a \emph{broadcast
group} and can share one stream. Two schedules with identical
butterfly pairings,
bit-reversed input and output, and the minimum 1,016 FIFO words can
require $(4,4,4,4)$ or $(1,1,2,4)$ groups in the last four
stages. The total falls from 16 streams to 8. Can one schedule
minimize the number of groups at every stage simultaneously
while preserving the output order?

System layout also influences which coefficients arrive together.
In PipeZK \cite{zhang2021pipezk}, parallel NTT modules write
columns into a buffer that drains by rows to preserve row-major
off-chip storage. F1 \cite{feldmann2021f1} uses a transpose and a reverse
transpose to implement column and row permutations in its
automorphism unit.
For power-of-two matrix dimensions, switching between row-major
and column-major traversal exchanges the two index-bit groups.
We therefore treat the input bit order as an explicit scheduling
parameter to accommodate a wider range of interfaces.

With a given input order, a minimum-FIFO schedule that
maximizes sharing may leave the output in an order that the
next module cannot accept directly. Restoring the required
order then costs extra storage.
If only the last few stages use online twiddle-factor generators
(TFGs), how much output storage is needed to maximize sharing
in just those stages?

A single TFG can supply an entire broadcast group. The lane bits
determine how many streams are needed, while the time bits determine
the order of twiddles in each stream. Reordering time bits
can make the exponent increment vary between cycles, precluding
direct use of a fixed-multiplier recurrence \cite{im2024tfg}.
Zaman \emph{et al.} \cite{zaman2026lightweight} multiply two
table entries per twiddle. A balanced split requires
$O(\sqrt N)$ constants for the last stage. We derive the
increment from the time-bit positions and the cycle counter's
carry pattern. With fixed parallelism and feedback latency,
each online stage needs $O(\log N)$ constants per modulus
and direction. For a two-path, $2^{17}$-point NTT, the final
stage uses 32 seeds and at most 11 update factors in place of
two 256-entry tables. These savings accumulate across resident
moduli.

We track index bits to schedule data movement and generate
twiddles in a common framework. We make three contributions.
\begin{enumerate}
\item \textbf{Minimum FIFO storage and optimal sharing.}
For a given input order and pairing sequence, we derive the
minimum internal FIFO storage and characterize all reachable
outputs at that cost. For each output, one schedule minimizes
the broadcast group count at every stage simultaneously.
\item \textbf{Exact output reordering cost.}
For any target bit order, we compute the least extra storage
needed to maximize sharing in a chosen number of final stages.
At that cost, one $O(\log^2 N)$ construction minimizes the
stream count at every stage. It covers endpoint-first,
broadcast-first, and intermediate schedules. We identify all
matching interfaces that achieve $N-P$ internal FIFO words,
zero extra storage, and maximum sharing at every stage.
\item \textbf{Schedule-driven twiddle generation.}
The stage layouts specify BFU connections, interleaved seeds,
and shared update factors. We evaluate 64 synthesis configurations
and nine routed 60-bit FPGA cores with $N$ from $2^{14}$ to
$2^{17}$ and $P\in\{2,4,8\}$.
\end{enumerate}

%% file: sections/02_background_model.tex
\section{Streaming Model and Design Objectives}
\label{sec:preliminaries}

\subsection{Pairing Dimensions and Physical Placement}

\begin{figure}[t]
 \centering
 \includegraphics[width=\columnwidth]{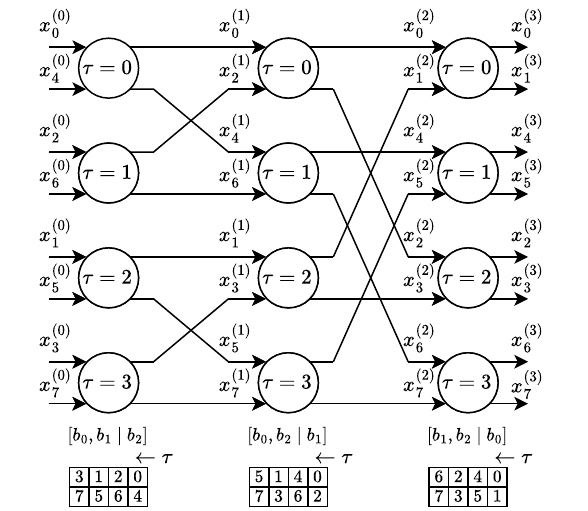}
 \caption{Butterfly pairing and stage-by-stage bit placement for $N=8$, $P=2$.}
 \label{fig:pairing}
\end{figure}

Let $N=2^m$ and let $\omega_N$ be a primitive $N$-th root modulo
the prime coefficient modulus $q$. The cyclic NTT is
\begin{equation}
 X[v]=\sum_{u=0}^{N-1}x[u]\omega_N^{uv}\pmod q.
 \label{eq:ntt}
\end{equation}
In Fig.~\ref{fig:pairing} ($N=8$, $P=2$), the first butterfly
pairs $x[0]$ and $x[4]$. Their indices $(000)_2$ and $(100)_2$
differ only in $b_2$. We keep these indices as labels for the
sum and difference, respectively. Thus $b_2$ first distinguishes
the two inputs and then identifies the output branch.

Let $x_i^{(s)}$ denote the value with label
$i=(b_{m-1}\cdots b_0)_2$ before stage $s$, with
$x_i^{(0)}=x[i]$. Stage $s$ pairs labels that differ only in bit
\begin{equation}
 h_s=m-1-s,\qquad s=0,\ldots,m-1.
 \label{eq:pairing}
\end{equation}
In Fig.~\ref{fig:pairing}, the stages pair along
$b_2$, $b_1$, and $b_0$, in that order. For each pair, the sum
inherits the label with $b_{h_s}=0$ and the difference the one
with $b_{h_s}=1$. We call this dimension \emph{processed} once
its butterfly stage is complete \cite{garrido2019bitdimension,zhang2025bsr}.

A $P=2^r$-parallel MDC accepts $P$ coefficients per cycle, where
$1\le r\le m$. Its $r$ lane dimensions distinguish coefficients
within a cycle, and its $k=m-r$ time dimensions distinguish the
$H=N/P=2^k$ cycles of a frame. We write a placement as
\begin{equation}
 \mathcal O=[T_{k-1},\ldots,T_0\mid L_{r-1},\ldots,L_0].
 \label{eq:placement}
\end{equation}
Each slot holds a logical dimension $b_j$. In an index or
exponent, $b_j$ denotes its binary value. Algorithms use the
integer label $j$. A layout determines when and on which lane
each value arrives. We number physical slots from $L_0$ upward:
$\operatorname{pos}(L_u)=u$ and $\operatorname{pos}(T_j)=r+j$.
Once the pairing bit occupies a lane slot, fixed wiring places
it at $L_0$ so adjacent lanes feed one butterfly unit (BFU).

For example, the input $[b_0,b_1\mid b_2]$ in
Fig.~\ref{fig:pairing} presents $(0,4)$, $(2,6)$, $(1,5)$, and
$(3,7)$ as the local cycle $\tau$ advances from zero to three
(right to left in the figure). Each pair differs only in $b_2$.
The next placements bring $b_1$ and then $b_0$ to $L_0$.

A schedule specifies the physical layouts between stages.
The pairing sequence in \eqref{eq:pairing} stays fixed.

Consecutive pairing bits already in lanes require only fixed wiring.
We use CT butterflies $(u,v)\mapsto(u+Wv,u-Wv)$ modulo $q$.

\subsection{Exchange Costs and Endpoint Recovery}

\begin{figure}[t]
 \centering
 \includegraphics[width=\columnwidth]{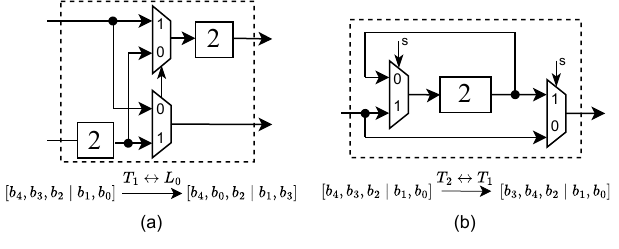}
 \caption{Exchange circuits and corresponding bit-placement changes: (a) DSD; (b) SDS.}
 \label{fig:model}
\end{figure}

Define the storage weight of physical position $p$ by
\begin{equation}
 w(p)=\begin{cases}0,&p<r,\\2^p,&p\ge r.\end{cases}
 \label{eq:weight}
\end{equation}
An elementary exchange between positions $p<q'$ costs
$w(q')-w(p)$ coefficient words
\cite{garrido2019bitdimension}. Lane--lane exchanges are fixed wiring.
A time--lane exchange uses the delay--switch--delay (DSD) circuit
in Fig.~\ref{fig:model}(a); a time--time exchange uses the
switch--delay--switch (SDS) circuit in Fig.~\ref{fig:model}(b).
The datapath uses $P/2$ two-lane DSD units or $P$ one-lane SDS
units, giving the costs in Table~\ref{tab:exchange-cost}.
Here $\ell$ in DSD$(\ell)$ and SDS$(\ell)$ denotes latency in
cycles. In Fig.~\ref{fig:model}, DSD$(2)$ exchanges $T_1$ with
$L_0$, whereas SDS$(2)$ exchanges $T_2$ with $T_1$. Both cost
$2P$ words.

\begin{table}[t]
\caption{Elementary exchange costs across $P$ lanes}
\label{tab:exchange-cost}
\centering
\begin{tabular}{lcc}\toprule
Exchange&FIFO words&Word-wide 2:1 MUXes\\\midrule
$L_u\leftrightarrow L_v$&0&0\\
$T_j\leftrightarrow L_u$&$P2^j$&$P$\\
$T_j\leftrightarrow T_i$, $j>i$&$P(2^j-2^i)$&$2P$\\\bottomrule
\end{tabular}
\end{table}
The corresponding permutation latency is the FIFO count divided by
$P$. Butterfly and arithmetic pipeline registers are accounted for
separately. We optimize the sum of these logical exchange costs.
Section~\ref{subsec:fusion} maps the resulting chains to fused circuits
with the same FIFO count and permutation latency.

Let $F$ denote internal reordering storage, including preparation
for the first butterfly. The layout immediately after the last butterfly is the
\emph{endpoint} $\mathcal O_{\mathrm{out}}$. The next module
requires a \emph{target} $\mathcal O_{\mathrm{tar}}$. If these
differ, a final permutation, the \emph{tail}, costs
\begin{equation}
 T=\sum_{b}\max\{w(\operatorname{pos}_{\mathrm{out}}(b))
                 -w(\operatorname{pos}_{\mathrm{tar}}(b)),0\}.
 \label{eq:tail}
\end{equation}
This is the minimum delay-storage cost of the endpoint bit permutation
\cite{garrido2019bitdimension}. Since both layouts have the same total weight, $T=0$ holds
exactly when every time slot matches. Any remaining lane permutation
is free wiring.

The stages process label bits from most to least significant,
but their branch bits form the output index from least to most
significant (Section~\ref{subsec:broadcast}). Thus
\begin{equation}
 x_i^{(m)}=X[\operatorname{rev}_m(i)],
 \label{eq:output-index}
\end{equation}
where $\operatorname{rev}_m$ reverses the $m$ label bits.
In Fig.~\ref{fig:pairing}, label $4=(100)_2$ now carries
$X[1]$ because $(001)_2=1$. To match the input order, $X[1]$
must appear in the same lane and frame-relative cycle as $x[1]$.
By \eqref{eq:output-index}, $b_i$ carries output-index bit
$m-1-i$. Matching the position of each corresponding input bit requires
\begin{equation}
 \operatorname{pos}_{\mathrm{tar}}(b_i)
 =\operatorname{pos}_{\mathrm{in}}(b_{m-1-i}).
 \label{eq:same-interface}
\end{equation}
For the input $[b_0,b_1\mid b_2]$ in Fig.~\ref{fig:pairing},
\eqref{eq:same-interface} gives the target $[b_2,b_1\mid b_0]$. The pipeline uses
$N-P=6$ FIFO words internally but ends at $[b_1,b_2\mid b_0]$.
Exchanging the two time bits costs two more words. We therefore
optimize internal and tail storage separately. The next module
may also specify a different target.

\subsection{Scheduling Objectives}

For a given input, we first minimize $F$. Two choices remain.
The endpoint determines $T$. The route to that endpoint determines
the number $G_s$ of distinct twiddles requested in a cycle at
stage $s$. BFUs using the same twiddle form a \emph{broadcast group}.
The endpoint-first (EP) strategy minimizes $T$ and then minimizes
$G_s$ simultaneously for all $s$. The broadcast-first (BC)
strategy first minimizes every $G_s$ and then minimizes $T$.
We will obtain both from one construction by specifying how many
final stages must attain their individual broadcast bounds.
Both strategies operate on permutations of the $m$ index bits
under \eqref{eq:pairing}.

%% file: sections/03_unified_method.tex
\section{Minimum-FIFO Scheduling and the Cost of Broadcast}
\label{sec:minfifo}

We first fix an endpoint and optimize the route to it. We then
choose the endpoint itself, trading output reordering against
twiddle sharing. Both steps preserve minimum internal storage.

\subsection{Minimum FIFO and the Direction of Movement}
\label{subsec:fifo}

For a prescribed input layout, the minimum internal FIFO cost is
\begin{equation}
 F^*(\mathcal O_{\mathrm{in}})=N-P+
 w(\operatorname{pos}_{\mathrm{in}}(b_{m-1})).
 \label{eq:min-fifo}
\end{equation}
Each swap of $b_{m-1}$ costs the absolute change in its
position weight. Since a lane has weight zero, the
total cost is at least the initial weight of $b_{m-1}$. Any
descending path attains this bound.

After the first butterfly, all time bits are unprocessed. Let
$\Phi$ be the sum of the position weights of the unprocessed
bits. It must fall from $\sum_{p=r}^{m-1}2^p=N-P$ to zero.
A butterfly processes a lane bit of weight zero and leaves
$\Phi$ unchanged. Consider an exchange costing
$C=w(q')-w(p)>0$ for $p<q'$. If only the upper bit is
unprocessed, its move down reduces $\Phi$ by exactly $C$.
If only the lower bit is unprocessed, $\Phi$ rises by $C$.
If both have the same status, $\Phi$ is unchanged.

Reducing $\Phi$ to zero therefore costs at least $N-P$ words.
Swapping each required time bit with a processed lane bit attains this
bound. Equality requires every paid exchange after the first
butterfly to move an unprocessed bit down and a processed bit
up. Lane permutations remain free.

A processed bit moving from a lane to time \emph{retires}.
The reverse crossing by an unprocessed bit is an \emph{import}.
Retired bits can only rise, so they cannot overshoot
their final slots. Bits destined for lanes never retire. An import can still follow different paths.
Importing from $T_j$ via $T_i$, $j>i$, costs
\begin{equation}
 P(2^j-2^i)+P2^i=P2^j,
 \label{eq:trajectory-cost}
\end{equation}
the same as a direct exchange.

After stage 1 in Fig.~\ref{fig:pairing}, the layout is
$[b_0,b_2\mid b_1]$. Importing $b_0$ directly from $T_1$
costs four words and leaves $[b_1,b_2\mid b_0]$. Reordering
the output then costs two more words. If we first exchange
$T_1$ with $T_0$ and then $T_0$ with $L_0$, the same import
costs $2+2=4$ words and reaches the target $[b_2,b_1\mid b_0]$.
Changing the route eliminates the tail while keeping internal
storage at six words.

\subsection{CT Twiddle Dependence and Broadcast Groups}
\label{subsec:broadcast}

\paragraph{CT decomposition and inherited labels}
In Fig.~\ref{fig:pairing}, stage 0 pairs $x[0]$ with $x[4]$
and $x[2]$ with $x[6]$. Stage 1 combines these two-point
transforms into a four-point transform of the even inputs.
Stage 2 combines this result with its odd counterpart to obtain $X[v]$.

After $s$ stages, each local transform combines $2^s$
inputs spaced $2^{m-s}$ apart. For starting index $a$ and
local output index $\nu$, define
\begin{equation}
 Y_{s,a}(\nu)=\sum_{t=0}^{2^s-1}
 x[a+2^{m-s}t]\omega_{2^s}^{t\nu},
 \label{eq:subtransform}
\end{equation}
where $0\le a<2^{m-s}$, $0\le\nu<2^s$, and
$\omega_{2^s}=\omega_N^{2^{m-s}}$. The recursion starts at
$Y_{0,a}(0)=x[a]$ and ends at $Y_{m,0}(v)=X[v]$.

In the eight-point example, $b_2$ selects the sum or difference
of each pair and thus indexes the two-point outputs. Stage 1
combines outputs with the same $b_2$ using $\omega_4^{b_2}$.
Its branch bit $b_1$ extends the index to $b_2+2b_1$
(Table~\ref{tab:ct-labels}).

\begin{table}[t]
\caption{Inherited labels and twiddle exponents for $N=8$}
\label{tab:ct-labels}
\centering
\begin{tabular}{cccl}\toprule
Stage&Pairing bit&$E_s$ in $\omega_8^{E_s}$&Local output index $\nu_{s+1}$\\\midrule
0&$b_2$&0&$b_2$\\
1&$b_1$&$2b_2$&$b_2+2b_1$\\
2&$b_0$&$b_2+2b_1$&$b_2+2b_1+4b_0$\\\bottomrule
\end{tabular}
\end{table}

\paragraph{CT stage recurrence}
At stage $s$, let $h_s=m-1-s$. Splitting the sum for
$Y_{s+1,a}$ into even and odd terms gives
\begingroup
\small
\begin{equation}
 Y_{s+1,a}(\nu+2^s b_{h_s})
   =Y_{s,a}(\nu)+(-1)^{b_{h_s}}\omega_{2^{s+1}}^\nu
       Y_{s,a+2^{h_s}}(\nu),
 \label{eq:ct-combine}
\end{equation}
\endgroup
where $0\le a<2^{h_s}$ and $0\le\nu<2^s$.
The two inputs differ in $b_{h_s}$, and the additive and subtractive
outputs inherit its values zero and one. Starting with $\nu_0=0$,
each stage extends the local output index as
\begin{equation}
 \nu_{s+1}=\nu_s+2^s b_{h_s},\qquad
 \nu_s=\sum_{j=0}^{s-1}2^j b_{m-1-j}.
 \label{eq:local-output-index}
\end{equation}
In particular, $x_i^{(s)}=Y_{s,\,i\bmod 2^{m-s}}(\nu_s)$:
the unprocessed low bits select the input residue class, while the
processed high bits encode its output index in reverse significance.
At $s=m$, this proves \eqref{eq:output-index}.

Converting the multiplier in \eqref{eq:ct-combine} to the common
root $\omega_N$ gives
\begin{equation}
 E_s=2^{h_s}\nu_s
       =\sum_{j=0}^{s-1}2^{h_s+j}b_{m-1-j}.
 \label{eq:ct-exponent}
\end{equation}
Only previously processed dimensions contribute. The current
pairing dimension and the unprocessed dimensions have zero weight.

\paragraph{Broadcast groups and retirement}
For CT, a processed dimension on the time axis changes the twiddle
between cycles. One on the lane axis creates differences between
concurrent BFUs. If $c_s$ processed dimensions remain in lanes
before stage $s$, then
\begin{equation}
 G_s=2^{c_s}\ge g_s^*,\qquad
 g_s^*=2^{\max(0,s-k)}.
 \label{eq:broadcast-bound}
\end{equation}
The equality follows because the nonzero weights in
\eqref{eq:ct-exponent} are distinct powers of two, and their total is
less than $N$. Distinct combinations of processed lane bits therefore
give distinct exponents modulo $N$ and distinct powers of the primitive
root. The pairing dimension has zero weight.
Only $k$ time slots are available, so at least $\max(0,s-k)$ of the $s$ processed bits remain in lanes.

Even with fixed interfaces, exchange timing affects $G_s$. Take $N=8$, $P=4$ and bit-reversed
input $[b_0\mid b_1,b_2]$. Stage 1 pairs on $b_1$ and uses
$\omega_4^{b_2}$. If we exchange $b_2$ and $b_0$ before
stage 1, the layout is $[b_2\mid b_0,b_1]$. Both BFUs see the
same $b_2$ in each cycle and share one twiddle. Delaying the
exchange until after stage 1 gives $[b_0\mid b_2,b_1]$ at the
input to that stage. Now $b_2$ distinguishes the BFUs, so one
needs unity and the other $\omega_4$.
Both schedules use four FIFO words and yield the same output
up to lane wiring.

The Gentleman--Sande (GS) butterfly
$(u,v)\mapsto(u+v,(u-v)W)$, as used in GS-MDC
\cite{geng2024gsmdc}, has the opposite dependence. For the same
pairing order, $E_s^{\mathrm{GS}}=2^s\sum_{j=0}^{h_s-1}2^j b_j$.
GS sharing favors keeping unprocessed bits in time. CT sharing
instead favors retiring processed bits, exactly the direction
allowed by minimum-FIFO movement.

\subsection{Reachable Endpoints and Their Construction}
\label{subsec:reachability}

For a fixed endpoint, CT sharing favors retiring each bit
destined for time immediately after its butterfly. Can we
do so without delaying a later pairing?

Let $\overline{\mathcal O}_{\mathrm{in}}$ be the layout after any
minimum-cost preparation placing $b_{m-1}$ in a lane.
Original labels refer to this layout. Arrays start at $L_0$, so
the upper time suffix $[p:m]$ contains slots $p,\ldots,m-1$
for $p\ge r$.

\begin{theorem}[Endpoint reachability]
\label{thm:reachability}
An endpoint $\mathcal O_{\mathrm{out}}$ is reachable with $N-P$
further FIFO words if and only if, for every $r\le p<m$,
\begin{equation}
 \operatorname{sort}(\mathcal O_{\mathrm{out}}[p:m])
 >_{\mathrm{cw}}
 \operatorname{sort}(\overline{\mathcal O}_{\mathrm{in}}[p:m]).
 \label{eq:reachable}
\end{equation}
Each sorted output label must exceed its input counterpart. For any such
endpoint, one schedule retires each bit destined for time
immediately after its butterfly.
\end{theorem}

For the time order $[0,1]$ in Fig.~\ref{fig:pairing}, both
$[1,2]$ and $[2,1]$ pass. The top label exceeds 0 and the
sorted pair $(1,2)$ strictly exceeds $(0,1)$ componentwise.

\paragraph{Necessity}
Every original bit in a time suffix must leave it to reach a
lane. By Section~\ref{subsec:fifo}, its replacement is a processed
bit that cannot move back down. Since pairing proceeds in
descending order, each original label has a distinct,
larger replacement, proving \eqref{eq:reachable} after sorting.
Equivalently, for every threshold $h$,
\begingroup
\small
\begin{equation}
 |\{b\in\mathcal O_{\mathrm{out}}[p:m]:b>h\}|
 \ge |\{a\in\overline{\mathcal O}_{\mathrm{in}}[p:m]:a\ge h\}|.
 \label{eq:suffix-count}
\end{equation}
\endgroup

\paragraph{From exchanges to assignments}
Our construction completes each import between consecutive
butterfly stages. In Fig.~\ref{fig:pairing}, $b_2$ must first take
$T_0$ to import $b_1$ since its final slot $T_1$ holds $b_0$.
After the next butterfly, $b_2$ rises to $T_1$, moving $b_0$
down to $T_0$. Then $b_1$ takes $T_0$, bringing $b_0$ into a lane.

A time slot is \emph{selected} once its original bit enters a
lane. We require retired bits to occupy exactly the selected
slots after each complete import. Each retirement adds one
slot and retains the others, though their occupants may change.

Treat each retirement as a task. Assign each task $b$ a distinct
selected slot no higher than its final position
$f(b)=\operatorname{pos}_{\mathrm{out}}(b)$. Adding a slot is feasible
if all tasks fit after reassignment.

\paragraph{Meeting the import deadlines}
Before pairing on $h$, we must have imported every bit
originally in a time slot with label $\ge h$. Let $J_h$ be
these slots and $\mathcal S_h$ the slots actually selected.
We need $J_h\subseteq\mathcal S_h$. Slots in
$\mathcal S_h\setminus J_h$ record early imports made possible
by spare lane capacity. In the four-path example of Section~\ref{subsec:broadcast},
$b_1$ starts in a lane, so $J_1=\varnothing$, yet retiring $b_2$
imports $b_0$, giving $\mathcal S_1=\{T_0\}$.

Fix a deadline $h$. With immediate retirement, the tasks
are the bits destined for time with labels $>h$. Fill $J_h$
from highest to lowest. At slot $p$, \eqref{eq:suffix-count}
counts tasks with $f(b)\ge p$ on the left and required slots
at or above $p$ on the right. Thus an eligible task remains.
Give each remaining task its final slot, moving any displaced
task to its own final slot in turn. Each displacement goes
strictly higher because final slots are distinct.

These independent assignments may discard earlier selections.
Can one schedule cover every $J_h$? At each retirement we add
the feasible slot with the largest original label. We apply the
following lemma with $Q=J_h$.

\begin{lemma}[Ordered assignment extension]
\label{lem:assignment}
Tasks arrive one at a time with fixed sets of allowed slots.
Suppose the tasks seen so far always fit in distinct slots.
Keep all selected slots and add one feasible slot per task,
allowing reassignment. Fix a set of slots $Q$ and prefer additions
from $Q$ whenever feasible. After each step the number of
selected slots in $Q$ is the maximum over all assignments
of the tasks so far.
\end{lemma}

\begin{IEEEproof}
Induct from the empty assignment. Suppose $M$ covers $c$
slots in $Q$, the most possible. Let $M'$ maximize coverage after
the new arrival, ignoring prior choices. It covers at most
$c+1$ since removing the new task leaves at most $c$.

Follow the new task to its slot in $M'$. If occupied in $M$,
follow that occupant to its slot in $M'$ and repeat. Both
assignments are one-to-one and the new task is absent from
$M$, so the chain ends at a slot $q$ unused by $M$.

Applying the chain to $M$ retains all old slots and adds
only $q$. Conversely, deleting the new task from $M'$ and
restoring the old assignments along the chain frees only $q$.
If $M'$ covers $c+1$ slots in $Q$, then $q\in Q$. Otherwise
the old tasks alone would cover $c+1$, contradicting the
optimality of $M$. Thus the rule gains one whenever possible
and retains $c$ otherwise.
\end{IEEEproof}

For each $h$, the original labels in $J_h$ exceed those
in all other time slots. The greedy rule therefore prioritizes
every $J_h$.
Since each can be covered in full, Lemma~\ref{lem:assignment}
gives $|\mathcal S_h\cap J_h|=|J_h|$ for all $h$ in one schedule.

\paragraph{Realizing the assignment}
Given any feasible addition, compare the current assignment
with one realizing it. The chain ends at the unique new slot.
If it visits $p$ then $q<p$, the bit $b$ entering $p$ can
go directly to $q$ since $f(b)\ge p>q$. Skip $p$, leaving
its occupant in place. Repeating this shortcut gives a strictly
increasing chain. Execute the swaps backward from the new slot
to the lane. Each swap lifts a processed bit and lowers the
same unprocessed bit. Once that bit reaches the lane, retired bits
again occupy exactly the selected slots.
Algorithm~\ref{alg:realize} finds these chains.

Each required bit is thus in a lane by its deadline and
stays until paired. Each retired bit ends at or below its final
slot. Both position sets are $r,\ldots,m-1$, so equal sums
force equality throughout. Fixed wiring orders the lanes.
By \eqref{eq:trajectory-cost}, the imports cost $N-P$ words in total.

\begin{corollary}[Twiddle sharing with fixed layouts]
\label{cor:fixed}
Fix a prepared input and a reachable endpoint. Let
$n_s^{\rm in}$ count input time labels $\ge h_s$ and
$n_s^{\rm out}$ count endpoint time labels $>h_s$.
Among minimum-FIFO schedules,
\begin{equation}
 2^{s-n_s^{\rm out}}\le G_s\le 2^{s-n_s^{\rm in}}.
 \label{eq:endpoint-groups}
\end{equation}
One schedule attains all lower bounds simultaneously.
Another attains all upper bounds simultaneously.
\end{corollary}

\begin{IEEEproof}
Before stage $s$, at least $n_s^{\rm in}$ imports are due and
at most $n_s^{\rm out}$ retirements are possible. Each import
retires one of the $s$ processed bits. Equation~\eqref{eq:broadcast-bound}
gives the bounds, and immediate retirement attains the lower ones.

For the upper bounds, swap the layouts and relabel $j$ as
$m-1-j$. Label 0 must end in a lane by \eqref{eq:reachable},
so the new first pairing bit starts in a lane. Relabeling
reverses sorted dominance on every suffix, and swapping
restores it. Apply Theorem~\ref{thm:reachability}, undo the
relabeling and read the exchanges and pairings backward.
Each immediate retirement becomes an import just before its
butterfly, giving exactly $n_s^{\rm in}$ imports before stage $s$.
\end{IEEEproof}

With immediate retirement, the slack $n_s^{\rm out}-n_s^{\rm in}$
in \eqref{eq:suffix-count} at $p=r$, $h=h_s$ counts early imports.
Each doubles the ratio of the bounds, giving one or two
groups at stage 1 in the four-path example.

\paragraph{Canonical input preparation}
If $b_{m-1}$ starts in time, repeatedly swap it with the
smallest label below its current slot until it reaches a lane.
Otherwise only fixed wiring is needed. This descending path
attains the preparation cost in \eqref{eq:min-fifo}.

Each crossed suffix loses $m-1$ and gains the first label
chosen below its boundary. Since the lower regions are nested,
this is the smallest original label below that boundary.
Uncrossed suffixes are unchanged. Every sorted suffix is now
componentwise no larger than after any other minimum-cost
preparation. By \eqref{eq:reachable}, this single preparation
preserves all reachable endpoints. We use it throughout.

\subsection{Exact Tail and Broadcast Costs From the Interfaces}
\label{subsec:endpoint}

Corollary~\ref{cor:fixed} settles the best route to one endpoint. We now choose among endpoints. A designer may
need maximum sharing only where twiddle tables are largest. Choose $0\le u\le r$ and require
$G_s=g_s^*$ for the last $u$ stages. Subject to this requirement
and minimum internal FIFO, we minimize the tail and then all
stage group counts simultaneously.

\paragraph{Required lane bits}
For $u>0$, the first constrained stage is $s=m-u\ge k$.
Attaining \eqref{eq:broadcast-bound} there requires all $k$ time
slots to hold processed bits. None can return to a lane.
Hence the last $u$ pairing bits, labeled $0,\ldots,u-1$, must
end in lanes. Conversely, reserving these bits for lanes and
retiring all final-time bits immediately attains the bound
throughout the last $u$ stages. The resulting candidate set for final time is
\[
 U_u=\{u,\ldots,m-1\}.
\]
At $u=0$ this is EP. At $u=r$ the only possible time set is
$\{r,\ldots,m-1\}$. Immediate retirement then attains
$g_s^*$ even for $s<k$ by \eqref{eq:endpoint-groups}. This is BC. Requiring more than $r$
final stages gives the same optimum as BC.

\paragraph{Count crossings at each boundary}
At boundary $p$, let $D_p$, $Q_p$, and $S_p$ denote the sets
of labels in positions $[p:m]$ of the prepared input, target,
and actual output, respectively. For $r\le p\le m$, define
\begin{equation}
 I_p(h)=|\{a\in D_p:a<h\}|,\quad
 Z_p(h)=|\{b\in Q_p:b\le h\}|.
 \label{eq:boundary-counts}
\end{equation}
A target label at most $h$ can replace only an input label
strictly below $h$. This explains the different thresholds.
We use $Z_p(-1)=0$. At $p=m$ all sets are empty. For $p<m$, each label in
$S_p\setminus Q_p$ crosses boundary $p$ on its way to the target.
With $\Delta w_p=w(p)-w(p-1)>0$, \eqref{eq:tail} becomes
\begin{equation}
 T=\sum_{p=r}^{m-1}\Delta w_p\,|S_p\setminus Q_p|.
 \label{eq:tail-boundaries}
\end{equation}

Each boundary can lose target labels for two reasons. Some
cannot meet the butterfly deadlines. Others must stay in lanes
to guarantee sharing. The following theorem shows that the
larger of these two losses suffices at every boundary.

\begin{theorem}[Interface costs]
\label{thm:costs}
For $0\le u\le r$, define
\begin{align}
 d_p&=\max_{0\le h<m}\{Z_p(h)-I_p(h)\}, \label{eq:deficit}\\
 d_p^{(u)}&=\max\{d_p,Z_p(u-1)\}. \label{eq:capped-deficit}
\end{align}
Among minimum-FIFO schedules meeting the last-$u$ requirement,
the minimum tail and the minimum stage group counts at that
tail are
\begin{align}
 T_u^*&=\sum_{p=r}^{m-1}\Delta w_p\,d_p^{(u)}, \label{eq:tail-cost}\\
 B_s^{(u)}&=\max_{r\le p\le m}\{Z_p(h_s)-d_p^{(u)}\},\label{eq:low-count}\\
 G_{s,u}^*&=2^{\max\{0,\,s-k+B_s^{(u)}\}}. \label{eq:profile}
\end{align}
One schedule attains every bound simultaneously.
\end{theorem}

\paragraph{Endpoint construction}
Fill time slots from highest to lowest. At $p$, the tasks are
the labels in $D_p$. Each task $a$ needs a distinct replacement
$b\in U_u$ with $b>a$. The candidates already selected for
higher slots form $S_{p+1}$. An unused label $b$ is feasible
if $S_{p+1}\cup\{b\}$ can match all of $D_p$, exactly the test
in \eqref{eq:reachable}. Choose the lexicographic maximum
\begin{equation}
 \underset{b\ \mathrm{feasible}}{\arg\max}\,
 \bigl(\min\{w(p),w(\operatorname{pos}_{\mathrm{tar}}(b))\},\,b\bigr).
 \label{eq:endpoint-choice}
\end{equation}
The first component is the tail saving relative to a label
targeting a lane. The second favors earlier butterflies.
A full matching exists since the prepared time labels exclude
$m-1$ and are strictly dominated by the largest $k$ labels,
all in $U_u$. Lemma~\ref{lem:assignment} therefore guarantees
an extension at every step.

\paragraph{Proof of the tail formula}
By \eqref{eq:suffix-count}, at most $I_p(h)$ members of $S_p$
can lie in $[0,h]$.
At least $Z_p(h)-I_p(h)$ target labels must therefore be missing,
as must all $Z_p(u-1)$ labels forbidden by $U_u$. These bounds
overlap. To see why their maximum suffices, discard the
$d_p^{(u)}$ smallest labels of $Q_p$. All survivors are allowed.
The number of survivors in $[0,h]$ is
$\max\{0,Z_p(h)-d_p^{(u)}\}\le I_p(h)$.
Match the survivors in increasing order to the smallest tasks
in $D_p$. The $i$th survivor has at least $i$ strictly smaller
tasks, so every match is valid.
The chain in Lemma~\ref{lem:assignment} extends this matching to all tasks using $U_u$ without losing any survivor. Hence $d_p^{(u)}$ is the fewest possible missing
labels at this boundary.

Fix $p$. While filling slots $q\ge p$, every allowed member of
$Q_p$ scores at least $w(p)$ in the first component of
\eqref{eq:endpoint-choice}, and every outsider scores less.
By Lemma~\ref{lem:assignment}, the rule maximizes coverage of
$Q_p$ when it reaches $p$. This holds for all boundaries at
once, proving \eqref{eq:tail-cost}. Since all $\Delta w_p$
are positive, every minimum-tail solution must have
$|Q_p\setminus S_p|=d_p^{(u)}$ at each boundary.

\paragraph{Proof of the stage profile}
Fix $s$ and call labels at most $h_s$ low and the other $s$
labels high. If $x$ low labels end in time, $s-(k-x)$ high
labels end in lanes. Each $Q_p$ must retain at least
$Z_p(h_s)-d_p^{(u)}$ low labels in $S_p$. Thus $x\ge B_s^{(u)}$,
which proves the lower bound in \eqref{eq:profile} by
\eqref{eq:endpoint-groups}.

If $x=0$, the empty suffix gives $B_s^{(u)}=0$. If all high
labels end in time, $G_s=1$ already. In every other case we
exhibit a boundary forcing all $x$ low labels to stay in time.
Each selected low label
$b$ had an unused, eligible high alternative. Indeed $b\ge u$,
and any larger unused label preserves feasibility. Define
\[
 v=\min_{\substack{b\in S_r\\ b\le h_s}}
 \min\{\operatorname{pos}_{\mathrm{out}}(b),
              \operatorname{pos}_{\mathrm{tar}}(b)\}.
\]
At the step attaining this minimum, the winning score is
$w(v)$. It must be positive because a high alternative wins any
tie. Hence $v\ge r$. Every high label targeting position $v$
or above must already occupy a higher slot, since otherwise
it would score at least $w(v)$ and defeat the selected low label. Consequently $S_v\cap Q_v$ contains every high
label of $Q_v$ and all $x$ selected low labels. The missing
labels are exactly $Z_v(h_s)-x=d_v^{(u)}$, proving
$x=B_s^{(u)}$. The same endpoint works for all $s$.
Immediate retirement completes the proof of
Theorem~\ref{thm:costs}.

Subtracting the unconstrained optimum gives the extra FIFO
cost of the broadcast requirement directly,
\begin{equation}
 T_u^*-T_0^*=\sum_{p=r}^{m-1}\Delta w_p\,
          \max\{0,Z_p(u-1)-d_p\}.
 \label{eq:price}
\end{equation}
Maximum sharing at every stage is free exactly when
$Z_p(r-1)\le d_p$ for every boundary, even if $T_0^*>0$.
Since \eqref{eq:price} is nondecreasing in $u$, a designer
can select the longest suffix that fits a given FIFO budget.
When $P=N$ there are no time slots, both costs vanish, and
\eqref{eq:profile} gives $2^s$ groups.

\paragraph{A single feasibility threshold}
There is no need to sort each trial suffix. Before adding the
prepared label $a$ at $p$, define the slack
$\sigma_h=I_{p+1}(h)-|\{b\in S_{p+1}:b\le h\}|$.
Adding $a$ increases slack for $h>a$, and selecting $b$ decreases
it for $h\ge b$. Hence $b$ is feasible exactly when
\begin{equation}
 b>\theta_p,\qquad
 \theta_p=\max\{h:0\le h\le a,\ \sigma_h=0\}.
 \label{eq:threshold}
\end{equation}
Label zero cannot enter a feasible time suffix, so $\sigma_0=0$.
Algorithm~\ref{alg:endpoint} uses one scan per slot.
The counts in \eqref{eq:boundary-counts} can likewise be
updated for all $h$ in one scan per boundary.

\begin{algorithm}[t]
\caption{Endpoint selection with $u$ constrained final stages}
\label{alg:endpoint}
\footnotesize
\begin{algorithmic}[1]
\Require $\mathcal O_{\mathrm{in}},\mathcal O_{\mathrm{tar}},m,r,0\le u\le r$
\Ensure Prepared layout $A$, final layout $O$, preparation list $Q$
\State $A\gets\mathcal O_{\mathrm{in}}$; $Q\gets[\,]$; $p\gets\operatorname{pos}_A(m-1)$
\While{$p\ge r$}
  \State $q\gets\arg\min_{0\le j<p} A[j]$
  \State $\mathrm{Swap}(A,p,q)$; $\mathrm{Append}(Q,(p,q))$; $p\gets q$
\EndWhile
\State $U\gets U_u$; $S\gets\varnothing$; $\sigma_h\gets0$ for $0\le h<m$
\For{$p=m-1,m-2,\ldots,r$}
  \State $a\gets A[p]$; $\theta\gets\max\{h:0\le h\le a,\ \sigma_h=0\}$
  \State $b\gets\arg\max_{j\in U,\ j>\theta}(\min\{w(p),w(\operatorname{pos}_{\mathrm{tar}}(j))\},j)$
  \State $O[p]\gets b$; $S\gets S\cup\{b\}$; $U\gets U\setminus\{b\}$
  \For{$h=0,\ldots,m-1$}
    \State $\sigma_h\gets\sigma_h+\mathbf{1}_{a<h}-\mathbf{1}_{b\le h}$
  \EndFor
\EndFor
\State $O[0:r]\gets\operatorname{sort}(\{0,\ldots,m-1\}\setminus S)$
\State \Return $A,O,Q$
\end{algorithmic}
\end{algorithm}

\subsection{Stage Realization by Successive Retirement}
\label{subsec:realize}

After processing $h_s$ at $L_0$, retire it if its final position
is in time. Each processed bit at $p$ can move to any time slot
$q$ with $p<q\le f(A[p])$, where $f=\operatorname{pos}_{\mathrm{out}}$.
Thus the time slots reachable in at most $j$ exchanges form a
contiguous interval starting at $r$ whenever nonempty. A
breadth-first search need only extend the right end of this
interval. Algorithm~\ref{alg:realize} records a shortest chain to
each new slot, selects the largest reachable unprocessed label,
and executes its chain in reverse. The largest label meets the
deadline priority. The shortest chain minimizes the exchanges
for this import.

\begin{algorithm}[t]
\caption{Stage realization by increasing exchange chains}
\label{alg:realize}
\footnotesize
\begin{algorithmic}[1]
\Require Prepared $A$, endpoint $O$, $m,r$, $f=\operatorname{pos}_{O}$
\Ensure Stage wiring $W_s$, layouts $\mathcal O_s$, chains $R_s$, final wiring
\For{$s=0,\ldots,m-1$}
  \State $W_s\gets(\operatorname{pos}_A(h_s),0)$; apply $W_s$ to $A$
  \State $\mathcal O_s\gets A$; $R_s\gets[\,]$ \Comment{Butterfly on $h_s$}
  \If{$f(h_s)\ge r$}
    \State $B\gets\{0\}$; $e\gets r-1$; $K[0:m]\gets\bot$
    \While{$B\ne\varnothing$} \Comment{Expand one distance layer}
      \State $e'\gets e$
      \For{$p\in B$ with $A[p]\ge h_s$}
        \State $j\gets f(A[p])$; $K[j]\gets p$; $e'\gets\max(e',j)$
      \EndFor
      \State $j\gets e+1$
      \For{$q=e+1,\ldots,e'$}
        \State $j\gets\max(j,q)$
        \While{$K[j]=\bot$} \State $j\gets j+1$ \EndWhile
        \State $\pi[q]\gets K[j]$
      \EndFor
      \State $B\gets\{q:e<q\le e'\}$; $e\gets e'$
    \EndWhile
    \State $q\gets\arg\max_{r\le j\le e,\ A[j]<h_s} A[j]$
    \While{$q\ne0$}
      \State $p\gets\pi[q]$; $\mathrm{Swap}(A,p,q)$
      \State $\mathrm{Append}(R_s,(p,q))$; $q\gets p$
    \EndWhile
  \EndIf
\EndFor
\State $W_{\mathrm{out}}\gets$ lane permutation from $A[0:r]$ to $O[0:r]$
\State \Return $\{W_s,\mathcal O_s,R_s\}_{s=0}^{m-1},W_{\mathrm{out}}$
\end{algorithmic}
\end{algorithm}

\begin{table}[t]
\caption{Cost of twiddle sharing for $N=256$, $P=32$.
All three schedules use $F=224$ words.}
\label{tab:tradeoff}
\centering
\small
\setlength{\tabcolsep}{3pt}
\begin{tabular}{lcrrrrrrrrr}\toprule
Requirement&Time labels&$T$&\multicolumn{8}{c}{Broadcast groups $G_s$}\\
$u$&$[T_2,T_1,T_0]$&(words)&$s=0$&1&2&3&4&5&6&7\\\midrule
0 (EP)&$[5,4,3]$&0&1&2&4&4&4&4&8&16\\
4&$[5,4,7]$&32&1&1&2&2&2&4&8&16\\
5 (BC)&$[5,7,6]$&96&1&1&1&1&2&4&8&16\\\bottomrule
\end{tabular}
\end{table}

Here $B$ is the current distance layer and $e$ the rightmost
reached position. The array $K$ indexes predecessors by their
distinct final positions. For each new slot $q$, choose the
smallest occupied index $j\ge q$. Earlier layers cannot reach
past $e$, so stale entries never qualify. Both the slot and
predecessor scans advance monotonically. Each retirement thus
takes $O(m)$ time. With inverse position arrays, the two algorithms
together take $O(m^2)=O(\log^2 N)$ word operations, including
the $m$ stage layouts. The bound excludes arithmetic constant
generation and RTL emission.

For $N=32$, $P=4$, consider
$[b_0,b_2,b_1\mid b_3,b_4]$, whose same-interface target is
$[b_4,b_2,b_3\mid b_1,b_0]$. All choices of $u$ select this target.
After the first butterfly, $b_4$ retires to $T_1$ to import $b_2$,
although its final slot is $T_2$. Sending it directly to $T_2$
would import $b_0$ and leave $b_2$ beyond the reach of the next
retiring dimension $b_3$, whose final slot is only $T_0$.
After its butterfly, $b_3$ retires to $T_0$ and imports $b_1$.
Thus $J_2=\{T_1\}$ but $\mathcal S_2=\{T_1,T_0\}$, since $b_1$
arrives early. After pairing, $b_2$ takes $T_1$ and shifts $b_4$ to $T_2$,
while $b_0$ enters the lane. The three
retirements cost $8$, $4$, and $16$ words, totaling $28=N-P$.
The group sequence is $(1,1,1,1,2)$ and the tail is zero.

\subsection{Perfect Orders and Endpoint Tradeoffs}
\label{subsec:perfect}

The preceding example attains zero tail and maximum broadcast.
In general, a target achieves both exactly when its final lane set is
$\{b_0,\ldots,b_{r-1}\}$ and it satisfies \eqref{eq:reachable}.
For the same-interface target in \eqref{eq:same-interface}, this gives
the following two conditions on the input.
\begin{enumerate}
\item Its lane set is $\{b_{m-r},\ldots,b_{m-1}\}$.
\item For every upper time suffix of length $\ell$, let
      $j_0<\cdots<j_{\ell-1}$ be its input labels. Then
\begin{equation}
 j_i+j_{\ell-1-i}<m-1,\qquad 0\le i<\ell.
 \label{eq:perfect-test}
\end{equation}
\end{enumerate}
Both conditions follow directly from the target mapping. Replacing
each input label $j$ by $m-1-j$ maps the first $r$ pairing dimensions
to the required final lane set. For an upper time region with sorted
input labels $j_0,\ldots,j_{\ell-1}$, the sorted target labels are
$m-1-j_{\ell-1},\ldots,m-1-j_0$. Substituting these into
\eqref{eq:reachable} gives $m-1-j_{\ell-1-i}>j_i$, which is
\eqref{eq:perfect-test}.

These conditions characterize the perfect input class. Its first
pairing dimension is already in a lane, so all choices of $u$ achieve
$F=N-P$, $T=0$, and $G_s=g_s^*$ at every stage. For bit-reversed input and output, \eqref{eq:endpoint-groups}
gives $2^{\max(0,s-k)}$ groups with immediate retirement and
$2^{\min(s,r-1)}$ with just-in-time imports. At $P=8$ and
$N=1024$ or $2^{17}$, the last four stages require $(1,1,2,4)$ or
$(4,4,4,4)$ groups, as in Section~\ref{sec:introduction}.

For a contrasting case, take $N=256$, $P=32$ and
\[
 \mathcal O_{\mathrm{in}}=[b_2,b_3,b_4\mid b_7,b_6,b_5,b_1,b_0].
\]
The matching target has time labels $[5,4,3]$, from highest to
lowest. It is reachable, so $d_p=0$ throughout. Requiring maximum
sharing in the last four stages excludes label 3 from time.
Only boundary $p=5$ loses a target label, costing 32 words.
Requiring all five final stages also excludes label 4. The
missing counts at $p=5,6,7$ become $(2,1,0)$, costing
$2\cdot32+1\cdot32=96$ words. Table~\ref{tab:tradeoff} shows
the effect on all eight stages. For the last four stages the
intermediate choice needs $2+4+8+16=30$ streams, the same as
BC, and saves 64 tail words.

%% file: sections/04_twiddle_projection.tex
\section{Online Twiddle Generation From Bit-Dimension Tracking}
\label{sec:twiddle-broadcast}

\subsection{From Stage Layouts to Twiddle Streams}

Suppose the last $K$ stages use online TFGs. Each distinct
twiddle in a cycle needs one stream within its stage.
Choosing $u=\min(K,r)$ in Algorithm~\ref{alg:endpoint}
minimizes the stream count across these stages and then the tail. Summing
\eqref{eq:broadcast-bound} gives
\begin{equation}
 \sum_{s=m-K}^{m-1}g_s^*=
 \begin{cases}
 P-P/2^K,&0\le K\le r,\\
 P-1+K-r,&r<K\le m.
 \end{cases}
 \label{eq:stream-count}
\end{equation}
The first $r$ stages counted back from the output contribute
$P/2,P/4,\ldots,1$ streams. Each additional stage contributes
one. A constant stream can use fixed wiring.

Assign logical dimension $b_j$ the coefficient it has in
\eqref{eq:ct-exponent}, or zero if it is not yet processed. At stage
$s$, let $A_{s,i}$ be the coefficient of the dimension occupying $T_i$.
Within a broadcast group $g$, the relevant lane bits are fixed and
contribute a constant $C_{s,g}$. The exponent becomes
\begin{equation}
 E_{s,g}(t)=C_{s,g}+\sum_{i=0}^{k-1}A_{s,i}t_i\pmod N,
 \label{eq:temporal-exponent}
\end{equation}
where $t_i$ is bit $i$ of the stage-local counter $0\le t<H$,
with $k=m-r$ bits and $H=N/P$ cycles per frame.
The weights are read directly from the layout produced
by Algorithm~\ref{alg:realize}.

For $N=32$, $P=4$, the perfect input
$[b_0,b_1,b_2\mid b_3,b_4]$ gives the stage-4 placement
$[b_4,b_3,b_2\mid b_1,b_0]$. Equation~\eqref{eq:ct-exponent} gives
$E_4=b_4+2b_3+4b_2+8b_1$. Hence
\begin{equation}
 (A_{4,0},A_{4,1},A_{4,2})=(4,2,1),\qquad
 C_{4,g}\in\{0,8\}.
 \label{eq:projection-example}
\end{equation}
The groups differ only in their constant offset,
so they share the update factors derived next.

\subsection{One Recurrence for Unit and Interleaved Updates}

Let $L_{\mathrm{fb}}$ be the delay from selecting a twiddle to
the return of its updated value, including operand alignment and
modular multiplication. With a multicycle multiplier, a recurrence
that feeds the next cycle stalls. Instead, advance each of
$\Lambda$ subsequences once every $\Lambda$ cycles, where
\begin{equation}
 \Lambda=2^d\ge L_{\mathrm{fb}},\qquad 0\le d<k.
 \label{eq:interleave}
\end{equation}
The low $d$ counter bits identify a subsequence. Adding $\Lambda$
leaves those bits unchanged, clears consecutive ones starting
at bit $d$, and sets the first zero above or at $d$. Its position
for $0\le t<H-\Lambda$ is
\[
 z_\Lambda(t)=\min\{i:d\le i<k,\ t_i=0\}.
\]
Write $W_{s,g}(t)=\omega_N^{E_{s,g}(t)}\bmod q$. The bit changes
give the exponent increment, update factor, and seed
\begin{align}
 \Delta_{s,z}^{(\Lambda)}&=A_{s,z}-\sum_{i=d}^{z-1}A_{s,i}
       \pmod N,\label{eq:delta}\\
 U_{s,z}^{(\Lambda)}&=\omega_N^{\Delta_{s,z}^{(\Lambda)}}\pmod q,
 \label{eq:jump-factor}\\
 S_{s,g,\rho}&=W_{s,g}(\rho),\qquad 0\le\rho<\Lambda.
 \label{eq:seeds}
\end{align}
With $z=z_\Lambda(t)$, each generator computes
\begin{equation}
 W_{s,g}(t+\Lambda)=W_{s,g}(t)U_{s,z}^{(\Lambda)}\pmod q.
 \label{eq:jump-update}
\end{equation}
The group offset $C_{s,g}$ cancels from \eqref{eq:delta}.
A stage therefore stores $\Lambda$ seeds per group and at most
$k-d$ shared update factors per direction, in addition to
pipeline state. A multiplier with initiation interval one
delivers one update per cycle. When $L_{\mathrm{fb}}>H/2$
no power of two satisfies \eqref{eq:interleave}, so varying
streams use ROM. If $k=0$ all streams are constant.

Table~\ref{tab:updates} illustrates the unit step
($\Lambda=1$, superscript omitted). With weights $(4,2,1)$,
the carry $011\to100$ adds $1-4-2=-5$ to both exponents.
At $\Lambda=2$, the same layout leaves $t_0$ unchanged.
Setting $t_1$ adds 2, whereas clearing $t_1$ and setting
$t_2$ adds $1-2=-1$. The two groups use seed exponents
$(0,4)$ and $(8,12)$, respectively.

\begin{table}[t]
\caption{Temporal exponents and unit-step updates at stage 4}
\label{tab:updates}
\centering
\begin{tabular}{ccrrrr}\toprule
$t$&$(t_2t_1t_0)_2$&$E_{4,0}$&$E_{4,1}$&$z_1(t)$&$\Delta_{4,z_1(t)}$\\\midrule
0&000&0&8&0&4\\
1&001&4&12&1&$-2$\\
2&010&2&10&0&4\\
3&011&6&14&2&$-5$\\
4&100&1&9&0&4\\
5&101&5&13&1&$-2$\\
6&110&3&11&0&4\\
7&111&7&15&--&--\\\bottomrule
\end{tabular}
\end{table}

\subsection{Circuit and Frame Alignment}

\begin{figure}[t]
 \centering
 \includegraphics[width=\columnwidth]{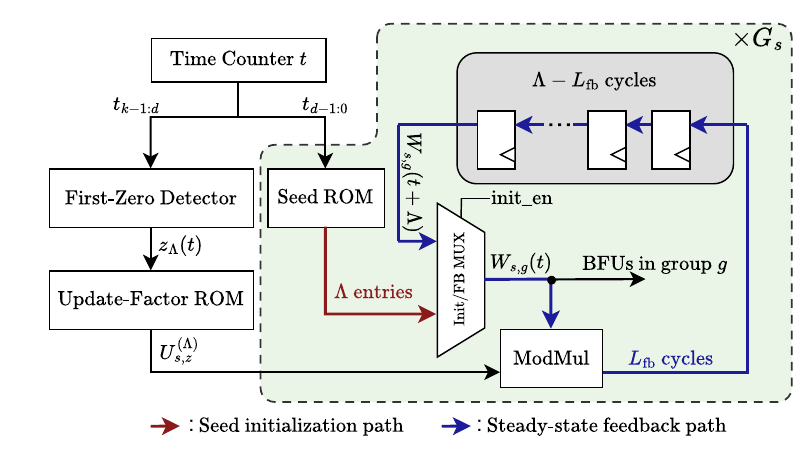}
 \caption{Interleaved TFG circuit. The shaded dashed region is replicated $G_s$ times. The counter, first-zero detector, and update table are shared.}
 \label{fig:tfg}
\end{figure}

Figure~\ref{fig:tfg} shows the shared counter, first-zero
detector, and update table. Each group has its own feedback
loop. Its multiplier updates twiddles while BFU multipliers
apply them to coefficients. The selector reads seeds for the
first $\Lambda$ cycles and returning products thereafter.
Padding the loop by $\Lambda-L_{\mathrm{fb}}$ cycles aligns
each return with its target cycle.

\begin{figure}[t]
 \centering
 \includegraphics[width=\columnwidth]{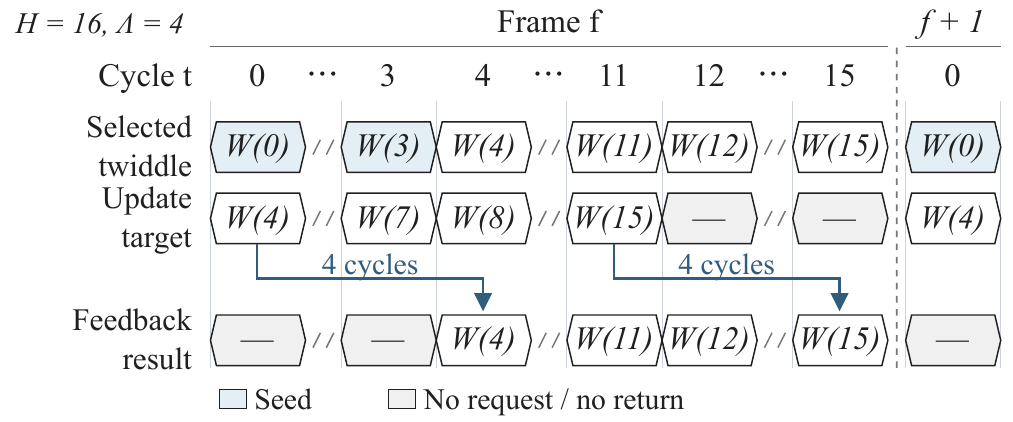}
 \caption{Interleaved TFG timing across a frame boundary for $H=16$, $\Lambda=4$, with intermediate cycles omitted. Arrows link the first and last update requests to their returns. Fixed stage and group subscripts on $W$ are omitted.}
 \label{fig:tfg-timing}
\end{figure}

The first seed must be prefetched before cycle zero when the
seed ROM is synchronous. Prefetching the update factor or
delaying the twiddle aligns the multiplier inputs, including
the first pair. These registers count toward $L_{\mathrm{fb}}$.
At the BFU, the coefficient and the selected twiddle carry the
same local cycle index.

The selector issues a valid update only for $t<H-\Lambda$.
The valid bit follows the operands through the pipeline and
padding, so the last request returns at $H-1$. For $H=16$ and
$\Lambda=4$ in Fig.~\ref{fig:tfg-timing}, requests at cycles
0--11 return at 4--15. The next frame starts immediately with
its own prefetched seed zero.

%% file: sections/05_architecture.tex
\section{Generated Hardware Architecture}
\label{sec:architecture}

\subsection{Fused DSD Realization of Exchange Chains}
\label{subsec:fusion}

\begin{figure}[t]
 \centering
 \includegraphics[width=\columnwidth]{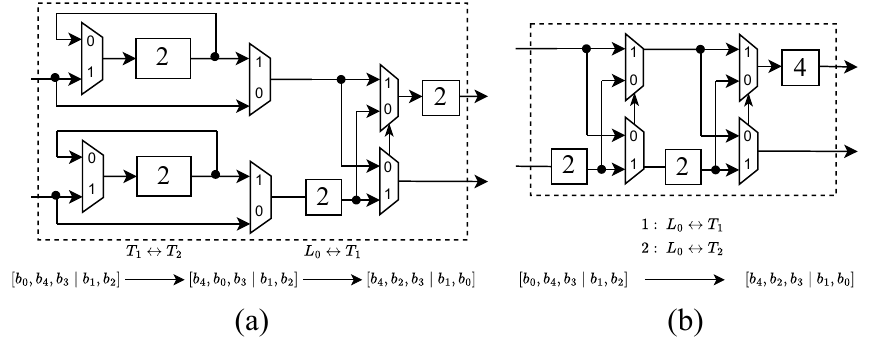}
 \caption{Exchange-chain realization for $N=32$, $P=4$: (a) the original SDS/DSD chain; (b) its fused DSD realization.}
 \label{fig:fusion}
\end{figure}

The input-preparation and retirement chains constructed in
Section~\ref{sec:minfifo} are monotone and each includes a lane position.
Using Garrido \emph{et al.}'s bit-permutation method
\cite{garrido2019bitdimension}, we implement them as DSD cascades
sharing a common lane and fuse their delays. Figure~\ref{fig:fusion}
compares the original SDS/DSD chain and its fused realization for
the $N=32$, $P=4$ example in Section~\ref{subsec:realize}.

For a chain of $t$ exchanges whose highest time slot is $p_t$,
fusion retains $w(p_t)$ FIFO words and $w(p_t)/P$ cycles of latency,
while reducing the word-wide multiplexer count from $(2t-1)P$ to $tP$.
It preserves the reorder block's input/output placements and latency,
and hence the minimum FIFO cost, selected endpoint, and per-stage
broadcast counts established in Section~\ref{sec:minfifo}.
A nonzero external tail is generated separately.

\begin{figure*}[t]
 \centering
 \includegraphics[width=\textwidth]{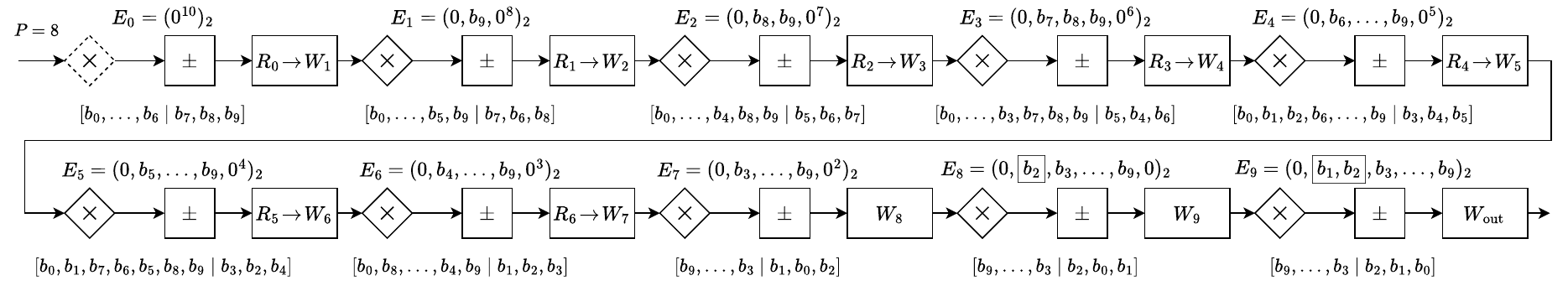}
 \caption{Ten-stage MDC for $N=2^{10}$, $P=8$, and bit-reversed input/output. Each diamond--$\pm$ pair represents four CT BFUs. Binary exponents are above the stages and bit layouts below; boxed bits distinguish broadcast groups.}
 \label{fig:architecture}
\end{figure*}

\subsection{Datapath and Broadcast Configuration}

The scheduler takes $N$, $P$, the input and target bit orders,
and $u$. It emits lane permutations, exchange chains, and a table
of stage placements. With the modulus and root specified, this
table determines the BFU connections, temporal weights, update
factors, and seeds. The generated wiring remains fixed when the
core reloads its arithmetic parameters.

Figure~\ref{fig:architecture} illustrates the resulting pipeline with
$N=2^{10}$, $P=8$, and bit-reversed input. Each coefficient bus
carries eight lanes. A multiplication diamond followed by a
$\pm$ block represents the $P/2=4$ CT butterflies in one stage;
the dashed stage-0 diamond is a unity bypass. Below each stage is
its input placement; above it is $E_s$ in binary, most significant
bit first, with $0^a$ denoting $a$ zero bits. Boxed lane dimensions
distinguish the broadcast groups. Each group shares one twiddle
stream, supplied by ROM or online generation without changing
the coefficient schedule.

Stages 0--7 use one broadcast group each. At stage 8, processed
lane dimension $b_2$ creates two groups; at stage 9, $b_1$ joins it
to create four. The first seven transitions contain fused retirement
blocks, totaling $N-P=1016$ FIFO words and reaching the target time
placement with zero tail. Each $R_s\to W_{s+1}$ block applies the
paid retirement exchanges followed by free lane wiring. The final
two transitions contain only $W_8$ and $W_9$; $W_{\mathrm{out}}$
is the identity for the displayed lane order.

The measured core uses CT for both ordinary NTT and INTT (CT/CT),
selecting $\omega_N$ or $\omega_N^{-1}$ and the corresponding TFG seeds and
factors. A frame-direction bit follows the data through reorder
blocks and BFUs. Inverse BFUs halve both outputs modulo $q$ per stage,
accumulating $2^{-m}=N^{-1}$. Coefficients remain normal
residues, while twiddles, seeds, factors, and feedback values are
scaled by $2^{60}$ modulo $q$. Montgomery multiplication preserves
this scale for TFG updates and returns normal BFU products.

Matching input and output orders permit direct recirculation
through the input port. A change in transform direction requires
no drain cycles. Reloading the modulus and twiddle parameters
does require draining the pipeline.

%% file: sections/06_evaluation.tex
\section{Evaluation}
\label{sec:evaluation}

\subsection{Schedule Verification}

\begin{figure*}[!t]
 \centering
 \includegraphics[width=\textwidth]{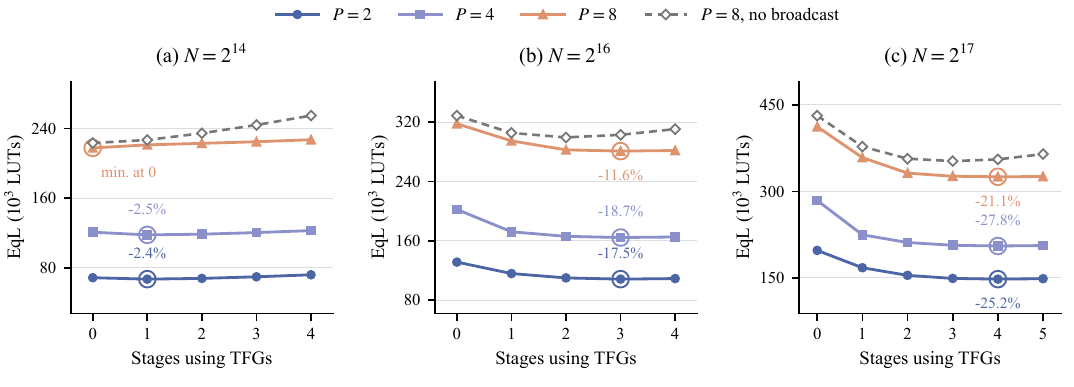}
 \caption{Equivalent LUTs versus the number of TFG stages for
 (a) $N=2^{14}$, (b) $N=2^{16}$, and (c) $N=2^{17}$.
 Curves in (c) extend to five stages.
 Gray dashes show the maximum-demand control at $P=8$.
 Panels use separate vertical scales.}
 \label{fig:tfg-trend}
\end{figure*}

For $1\le r\le m\le6$, we enumerated all 1,498 input layouts
up to free lane permutations. An independent shortest-path
search used states consisting of a stage and a layout, with
edges for every charged exchange and every legal butterfly
stage. It imposed no retirement rule. The search found 55,886
minimum-FIFO input--endpoint pairs. They agreed exactly with
Theorem~\ref{thm:reachability}, and Algorithm~\ref{alg:realize}
attained the minimum group counts for every reachable endpoint.
With the first pairing bit already in a lane, the search also
verified both extremes in \eqref{eq:endpoint-groups} for 9,428
input--endpoint pairs. In 4,003 pairs the two schedules differed
in at least one stage's group count despite identical endpoints.

We paired each input with every target at the same $m,r$ and
tested every $u=0,\ldots,r$. This gives 682,552 interface pairs
and 1,531,023 cases. Inputs sharing a prepared layout reuse
the same endpoint calculations. For every case, exhaustive
endpoint comparison, Theorem~\ref{thm:costs}, and the constructed
schedule agreed on the minimum tail and every stage count.
For 1,500 pairs, some $u$ gave $T_0^*<T_u^*<T_r^*$.

We also tested matching interfaces at $N=2^{17}$. We kept
$b_{16}$ in a lane, enumerated the remaining lane sets, and
placed the other labels in increasing order from $T_{k-1}$ to
$T_0$. The same strict tradeoff occurred in 36 of 120 layouts
at $P=8$ and 1,344 of 1,820 at $P=32$.

\subsection{Implementation Setup and Metrics}
\label{subsec:metrics}

We return to the bit-reversed interface of Section~\ref{sec:introduction}
for all nine 60-bit CT/CT cores implemented in Vivado 2023.2.
For each of $P=2,4,8$, we targeted the XC7VX485T-2 at
$N=2^{14}$ and $2^{16}$, and the XCU250-2L at $N=2^{17}$.
Each uses $N-P$ internal FIFO words, zero tail, and
maximum sharing at every stage. Resources and clock rates refer to the routed,
out-of-context core, including inverse normalization.
The TFGs use $\Lambda=32$ and $L_{\mathrm{fb}}=26$ cycles.

Temporal updates were checked against direct exponent evaluation.
Timing checks covered 969 feedback configurations over 157,734
cycles including frame transitions. Full-size RTL tests compared
every output coefficient with reference vectors for mixed
NTT/INTT streams, recirculation, and parameter reload after
draining the pipeline. The reload covers the modulus, twiddle
tables, seeds, and update factors.

Area is measured in equivalent LUTs (EqL)
\cite{ye2022pipentt,krieger2024openntt,zaman2026lightweight}:
\begin{equation}
 \mathrm{EqL}=\mathrm{LUT}+100\,\mathrm{DSP}+300\,\mathrm{BRAM}.
 \label{eq:eql}
\end{equation}
BRAM is counted in 36-kbit equivalents, with each 18-kbit block
contributing one half. Flip-flops are listed separately. To include
pipeline startup in a sustained workload, we use the average time per transform
over 100 consecutive transforms. With frame interval $H=N/P$,
first-output latency $L$ cycles, and frequency $f$ in MHz, it is
\begin{equation}
 \overline{T}=\frac{100H+L-1}{100f}\quad (\mu\mathrm{s}).
 \label{eq:average-time}
\end{equation}
The numerator spans the first input through the last output of the
100-frame stream. Following~\cite{zaman2026lightweight}, we report
the average area--time product (ATP) as $(\mathrm{EqL}/1000)\overline{T}$ in
kEqL$\cdot\mu$s and average throughput as $Nw/\overline{T}$ in Mb/s
for coefficient width $w$. We also report the area--cycle product (ACP),
$\mathrm{EqL}\,f\overline{T}/10^6$, in $10^6$ EqL$\cdot$cycles.
This product measures area and cycle efficiency independently of clock frequency.

\input{sections/06_comparison_table}

\subsection{Area Tradeoff in TFG Allocation}
\label{subsec:area}

The choice of internal schedule can change which stages benefit
from replacing a twiddle ROM with an online generator.
Figure~\ref{fig:tfg-trend} varies the number $K$ of final TFG
stages. Each curve holds the data schedule fixed. The 48 colored
points use maximum sharing. The 16 gray points deliberately maximize concurrent twiddle
demand for $P=8$ at the same $N-P$ FIFO words and zero tail.
This control measures the effect of scheduling within the
minimum-FIFO family.
These synthesis sweeps precede the fused implementations in
Table~\ref{tab:comparison}. Circles mark the minimum EqL on
each colored curve, with savings relative to $K=0$.

For $P=8$ and $K=4$, the two schedules realize the extremes
in \eqref{eq:endpoint-groups}. The shared design uses
$1+1+2+4=8$ generators and the control uses $4\times4=16$. The control costs
12.2\%, 10.3\%, and 9.3\% more EqL in order of increasing $N$.
At $N=2^{17}$, increasing $K$ from 3 to 4 replaces the ROMs of one
stage with one generator in the shared design and four in
the control. EqL falls by 950 in the former (326,271 to
325,321) and rises by 2,910 in the latter (352,567 to 355,477).

At $N=2^{14}$, the smallest designs use $K=1$ for $P=2,4$
and ROM throughout for $P=8$. At $N=2^{16}$, all three
broadcast curves reach their minimum at $K=3$. At $N=2^{17}$,
the minimum shifts to $K=4$, saving 25.21\%, 27.78\%, and
21.07\% for $P=2,4,8$, respectively. A fifth TFG stage
increases EqL by 0.51\%, 0.37\%, and 0.14\%. Earlier stages
have smaller tables to offset the added multiplier cost.

\subsection{Scaling with Transform Size and Parallelism}

Table~\ref{tab:comparison} lists the routed cores. The chosen values of $K$ for
$P=2,4,8$ are $(1,1,0)$ at $N=2^{14}$, $(3,3,4)$ at
$N=2^{16}$, and $(4,4,4)$ at $N=2^{17}$. At $N=2^{16}$, $P=8$, timing considerations favor four stages
over the synthesis-area minimum at three.

Increasing $P$ from 2 to 8 gives throughput gains of $3.93\times$
and $3.81\times$ at $N=2^{16}$ and $2^{17}$, versus EqL increases
of $2.59\times$ and $2.19\times$, respectively. Both sizes therefore
gain throughput faster than area, reducing ATP.

At $N=2^{14}$, $P=4$ reaches 300 MHz and an ATP of 1,577
kEqL$\cdot\mu$s, while $P=8$ reaches 275 MHz and an ATP of
1,590 kEqL$\cdot\mu$s. The latter provides the shortest average time, 7.54~$\mu$s,
illustrating the throughput--area choice.

\subsection{Comparison with Published Implementations}

Table~\ref{tab:comparison} compares 60--64-bit FPGA implementations,
including ordinary-transform configurations of Proteus (MDC-OP7/8),
Li's radix-16 processor, and SAM~\cite{hirner2023proteus,li2023integer,wang2023sam},
alongside designs supporting negacyclic convolution (NWC).
We recompute the metrics from source data before rounding.
The table distinguishes transform modes,
modulus restrictions, and direct recirculation.

Our $P=8$ designs achieve ATPs of 7,669 and 13,076 kEqL$\cdot\mu$s
at $N=2^{16}$ and $2^{17}$. Relative to the lowest ATP among the compared designs at
each size---9,816 for \cite{kocer2025sevenstep} and 38,833 for
\cite{mareta2024compact}---these are reductions of 21.9\% and 66.3\%.
At $N=2^{14}$, our $P=4$ implementation reaches an ATP of 1,577,
35.6\% below the best compared result of 2,449.
Without the frequency factor, our $P=8$ designs reduce the area--cycle
product by 7.1\% and 46.1\% at $N=2^{16}$ and $2^{17}$, respectively,
relative to the lowest compared product at each size.

Compared with the two-path design of Zaman \emph{et al.}~\cite{zaman2026lightweight}
on the U250 at $N=2^{17}$ and 60 bits, our two-path core reduces
EqL from 160.2k to 144.2k and average time from 264.77 to
157.61~$\mu$s, lowering ATP by 46.4\%. It uses 37 fewer DSPs and 20.5 more BRAMs.
Our core supports cyclic NTT/INTT with direct recirculation,
whereas Zaman \emph{et al.} include NWC support.

%% file: sections/06_comparison_table.tex
\begin{table*}[t]
\centering
\caption{Comparison of 60--64-bit FPGA NTT implementations.}
\label{tab:comparison}
\setlength{\tabcolsep}{2.0pt}
\renewcommand{\arraystretch}{1.00}
\scriptsize
\resizebox{\textwidth}{!}{%
\begin{tabular}{lrrrrrrrrrrrrrrrrl}
\toprule
\shortstack{Work /\\year} & $N$ & \shortstack{$\log_2 q$\\(bits)} & $P$ & \shortstack{Freq.\\(MHz)} & kLUT & kFF & DSP & BRAM & \shortstack{Time\\(cycles)} & \shortstack{Time\\($\mu$s)} & kEqL & ATP & \shortstack{ATP/\\ref.} & ACP & \shortstack{ACP/\\ref.} & \shortstack{TP\\(Mb/s)} & Device\\
\midrule
\cite{hirner2023proteus} / 2023$^{b}$ & $2^{14}$ & 64 & 2 & 150 & 26.7 & 21.2 & 260 & 63 & 8,275 & 55.17 & 71.6 & 3,950 & 2.50 & 592 & 1.36 & 19,007 & Virtex-7\\
\cite{kocer2025sevenstep} / 2025$^{a,c}$ & $2^{14}$ & 64 & 16 & 166 & 134.0 & 161.0 & 2,560 & 104 & 1,040 & 6.27 & 421.2 & 2,639 & 1.67 & 438 & 1.00 & 167,369 & Virtex-7\\
\cite{kocer2025sevenstep} / 2025$^{a,c}$ & $2^{14}$ & 64 & 16 & 250 & 234.1 & 255.7 & 3,280 & 96 & 1,036 & 4.14 & 590.9 & 2,449 & 1.55 & 612 & 1.40 & 253,035 & U280\\
\textbf{This work}$^{b,e}$ & $2^{14}$ & 60 & 2 & 300 & 24.4 & 49.4 & 280 & 41.5 & 8,278 & 27.59 & 64.8 & 1,789 & 1.13 & 537 & 1.23 & 35,624 & Virtex-7\\
\textbf{This work}$^{b,e}$ & $2^{14}$ & 60 & 4 & 300 & 46.4 & 95.9 & 560 & 39.5 & 4,141 & 13.80 & 114.3 & \textbf{1,577} & \textbf{1.00} & 473 & 1.08 & 71,211 & Virtex-7\\
\textbf{This work}$^{b,e}$ & $2^{14}$ & 60 & 8 & 275 & 85.7 & 176.6 & 1,040 & 70.5 & 2,073 & 7.54 & 210.9 & 1,590 & 1.01 & \textbf{437} & \textbf{1.00} & 130,413 & Virtex-7\\
\midrule
\cite{hirner2023proteus} / 2023$^{b}$ & $2^{16}$ & 64 & 2 & 150 & 31.3 & 24.4 & 300 & 255 & 33,097 & 220.65 & 137.8 & 30,405 & 3.96 & 4,561 & 2.02 & 19,009 & Virtex-7\\
\cite{li2023integer} / 2023$^{b,d}$ & $2^{16}$ & 64 & 16 & 260 & 70.0 & 93.0 & 132 & 236 & 16,656 & 64.06 & 154.0 & 9,865 & 1.29 & 2,565 & 1.13 & 65,473 & Virtex-7\\
\cite{wang2023sam} / 2023$^{a}$ & $2^{16}$ & 64 & 16 & 165 & 267.1 & 328.5 & 2,736 & 2,126 & $\approx$62,700 & 380.00 & 1,178.5 & 447,842 & 58.40 & 73,894 & 32.66 & 11,038 & U250\\
\cite{kocer2025sevenstep} / 2025$^{a,c}$ & $2^{16}$ & 64 & 16 & 153 & 181.0 & 200.0 & 3,264 & 310 & 4,100 & 26.80 & 600.4 & 16,089 & 2.10 & 2,462 & 1.09 & 156,519 & Virtex-7\\
\cite{kocer2025sevenstep} / 2025$^{a,c}$ & $2^{16}$ & 64 & 32 & 248 & 460.0 & 470.0 & 6,320 & 280 & 2,070 & 8.35 & 1,176.0 & 9,816 & 1.28 & 2,434 & 1.08 & 502,506 & U280\\
\cite{zaman2026lightweight} / 2026$^{b,c}$ & $2^{16}$ & 64 & 2 & 196 & 47.3 & 36.3 & 399 & 127 & 33,096 & 168.86 & 125.3 & 21,158 & 2.76 & 4,147 & 1.83 & 24,839 & Virtex-7\\
\textbf{This work}$^{b,e}$ & $2^{16}$ & 60 & 2 & 300 & 30.1 & 61.0 & 360 & 131.5 & 33,101 & 110.34 & 105.5 & 11,644 & 1.52 & 3,493 & 1.54 & 35,638 & Virtex-7\\
\textbf{This work}$^{b,e}$ & $2^{16}$ & 60 & 4 & 300 & 54.3 & 112.6 & 680 & 126.5 & 16,553 & 55.18 & 160.3 & 8,842 & 1.15 & 2,653 & 1.17 & 71,265 & Virtex-7\\
\textbf{This work}$^{b,e}$ & $2^{16}$ & 60 & 8 & 295 & 104.4 & 220.6 & 1,360 & 109.5 & 8,279 & 28.06 & 273.3 & \textbf{7,669} & \textbf{1.00} & \textbf{2,262} & \textbf{1.00} & 140,111 & Virtex-7\\
\midrule
\cite{wang2023sam} / 2023$^{a}$ & $2^{17}$ & 64 & 16 & 165 & 267.1 & 328.5 & 2,736 & 2,126 & $\approx$92,400 & 560.00 & 1,178.5 & 659,978 & 50.47 & 108,896 & 20.82 & 14,980 & U250\\
\cite{zaman2026lightweight} / 2026$^{b,c}$ & $2^{17}$ & 60 & 2 & 250 & 51.1 & 36.7 & 437 & 218 & 66,192 & 264.77 & 160.2 & 42,416 & 3.24 & 10,604 & 2.03 & 29,703 & U250\\
\cite{mareta2024compact} / 2024$^{a,c}$ & $2^{17}$ & 60 & 16 & 250 & 119.9 & 67.6 & 470 & 229 & 41,207 & 164.83 & 235.6 & 38,833 & 2.97 & 9,708 & 1.86 & 47,712 & U250\\
\textbf{This work}$^{b,e}$ & $2^{17}$ & 60 & 2 & 420 & 32.7 & 68.9 & 400 & 238.5 & 66,197 & 157.61 & 144.2 & 22,733 & 1.74 & 9,548 & 1.83 & 49,897 & U250\\
\textbf{This work}$^{b,e}$ & $2^{17}$ & 60 & 4 & 450 & 55.8 & 122.5 & 740 & 235.5 & 33,101 & 73.56 & 200.5 & 14,746 & 1.13 & 6,636 & 1.27 & 106,913 & U250\\
\textbf{This work}$^{b,e}$ & $2^{17}$ & 60 & 8 & 400 & 104.3 & 236.7 & 1,440 & 225.5 & 16,553 & 41.38 & 316.0 & \textbf{13,076} & \textbf{1.00} & \textbf{5,230} & \textbf{1.00} & 190,036 & U250\\
\bottomrule
\end{tabular}}
\par\vspace{3pt}
\begin{minipage}{\textwidth}\scriptsize
EqL $=$ LUT $+100\,$DSP $+300\,$BRAM (36-kbit equivalents).
Time is per NTT, averaged over 100 transforms for streaming cores.
ATP is in kEqL$\cdot\mu$s and ACP in $10^6$ EqL$\cdot$cycles.
Each ratio uses the minimum of that metric for our cores at the same $N$.
TP denotes throughput.
SAM cycles are estimated from measured execution time at 165 MHz.
\par
$^{a}$NTT only in the listed results. $^{b}$NTT/INTT implementation. $^{c}$NWC support (negacyclic transform, including MNTT/MINTT).
$^{d}$Special-form moduli only. $^{e}$Same-order recirculation without bubbles or a reorder block.
\end{minipage}
\end{table*}

%% file: sections/07_conclusion.tex
\section{Conclusion}
\label{sec:conclusion}

The timing of internal permutations determines how many
butterflies can share a twiddle, even with both interfaces
and FIFO storage fixed. The scheduler finds a route attaining
all stage minima for each reachable endpoint. If a different
target order is required, it computes the least output storage
compatible with the chosen degree of sharing. The resulting
layouts determine the online twiddle updates.
For the eight-path, $2^{17}$-point implementation, sharing halves
the generator count over the last four stages. The routed core
processes a frame every 16,384 cycles at 400 MHz and feeds the
inverse transform directly without an order converter.

%% file: main.bbl
\begin{thebibliography}{10}
\providecommand{\url}[1]{#1}
\csname url@samestyle\endcsname
\providecommand{\newblock}{\relax}
\providecommand{\bibinfo}[2]{#2}
\providecommand{\BIBentrySTDinterwordspacing}{\spaceskip=0pt\relax}
\providecommand{\BIBentryALTinterwordstretchfactor}{4}
\providecommand{\BIBentryALTinterwordspacing}{\spaceskip=\fontdimen2\font plus
\BIBentryALTinterwordstretchfactor\fontdimen3\font minus
  \fontdimen4\font\relax}
\providecommand{\BIBforeignlanguage}[2]{{%
\expandafter\ifx\csname l@#1\endcsname\relax
\typeout{** WARNING: IEEEtran.bst: No hyphenation pattern has been}%
\typeout{** loaded for the language `#1'. Using the pattern for}%
\typeout{** the default language instead.}%
\else
\language=\csname l@#1\endcsname
\fi
#2}}
\providecommand{\BIBdecl}{\relax}
\BIBdecl

\bibitem{cheon2019fullrns}
J.~H. Cheon, K.~Han, A.~Kim, M.~Kim, and Y.~Song, ``A full {RNS} variant of
  approximate homomorphic encryption,'' in \emph{Selected Areas in
  Cryptography---SAC 2018}, 2019, pp. 347--368.

\bibitem{bos2018kyber}
J.~Bos, L.~Ducas, E.~Kiltz, T.~Lepoint, V.~Lyubashevsky, J.~M. Schanck,
  P.~Schwabe, G.~Seiler, and D.~Stehl{\'e}, ``{CRYSTALS-Kyber}: A {CCA}-secure
  module-lattice-based {KEM},'' in \emph{Proceedings of the IEEE European
  Symposium on Security and Privacy (EuroS\&P)}, 2018, pp. 353--367.

\bibitem{ducas2018dilithium}
L.~Ducas, E.~Kiltz, T.~Lepoint, V.~Lyubashevsky, P.~Schwabe, G.~Seiler, and
  D.~Stehl{\'e}, ``{CRYSTALS-Dilithium}: A lattice-based digital signature
  scheme,'' \emph{IACR Transactions on Cryptographic Hardware and Embedded
  Systems}, vol. 2018, no.~1, pp. 238--268, 2018.

\bibitem{zhang2021pipezk}
Y.~Zhang, S.~Wang, X.~Zhang, J.~Dong, X.~Mao, F.~Long, C.~Wang, D.~Zhou,
  M.~Gao, and G.~Sun, ``{PipeZK}: Accelerating zero-knowledge proof with a
  pipelined architecture,'' in \emph{Proceedings of the ACM/IEEE 48th Annual
  International Symposium on Computer Architecture (ISCA)}, 2021, pp. 416--428.

\bibitem{mert2022flexible}
A.~C. Mert, E.~Karabulut, E.~{\"O}zt{\"u}rk, E.~Sava{\c s}, and A.~Aysu, ``An
  extensive study of flexible design methods for the number theoretic
  transform,'' \emph{IEEE Transactions on Computers}, vol.~71, no.~11, pp.
  2829--2843, Nov. 2022.

\bibitem{su2022multicore}
Y.~Su, B.-L. Yang, C.~Yang, Z.-P. Yang, and Y.-W. Liu, ``A highly unified
  reconfigurable multicore architecture to speed up {NTT/INTT} for homomorphic
  polynomial multiplication,'' \emph{IEEE Transactions on Very Large Scale
  Integration (VLSI) Systems}, vol.~30, no.~8, pp. 993--1006, Aug. 2022.

\bibitem{hirner2024proteus}
F.~Hirner, A.~C. Mert, and S.~S. Roy, ``{Proteus}: A pipelined {NTT}
  architecture generator,'' \emph{IEEE Transactions on Very Large Scale
  Integration (VLSI) Systems}, vol.~32, no.~7, pp. 1228--1238, Jul. 2024.

\bibitem{zhang2025bsr}
B.~Zhang, M.~Zhang, and S.~Yan, ``Binary subscript representation and efficient
  pipelined number theoretic transform,'' \emph{IEEE Transactions on
  Computer-Aided Design of Integrated Circuits and Systems}, vol.~45, no.~9,
  pp. 4316--4329, Sep. 2026.

\bibitem{wang2025gpma}
Z.~Wang, Y.~Yang, J.~Wang, J.~Hou, Y.~Su, and C.~Yang, ``A scalable and
  efficient {NTT/INTT} architecture using group-based pairwise memory access
  and fast interstage reordering,'' \emph{IEEE Transactions on Very Large Scale
  Integration (VLSI) Systems}, vol.~33, no.~2, pp. 588--592, Feb. 2025.

\bibitem{yang2022nttgen}
Y.~Yang, S.~R. Kuppannagari, R.~Kannan, and V.~K. Prasanna, ``{NTTGen}: A
  framework for generating low latency {NTT} implementations on {FPGA},'' in
  \emph{Proceedings of the 19th ACM International Conference on Computing
  Frontiers}, 2022, pp. 29--38.

\bibitem{garrido2021optimum}
M.~Garrido and P.~Paz, ``Optimum {MDC} {FFT} hardware architectures in terms of
  delays and multiplexers,'' \emph{IEEE Transactions on Circuits and Systems
  II: Express Briefs}, vol.~68, no.~3, pp. 1003--1007, Mar. 2021.

\bibitem{garrido2019bitdimension}
M.~Garrido, J.~Grajal, and O.~Gustafsson, ``Optimum circuits for bit-dimension
  permutations,'' \emph{IEEE Transactions on Very Large Scale Integration
  (VLSI) Systems}, vol.~27, no.~5, pp. 1148--1160, May 2019.

\bibitem{garrido2023dcis}
M.~Garrido and P.~Paz, ``A 5.2-{GS/s} 8-parallel 1024-point {MDC} {FFT},'' in
  \emph{Proceedings of the 38th Conference on Design of Circuits and Integrated
  Systems (DCIS)}, Nov. 2023, pp. 55--60.

\bibitem{feldmann2021f1}
A.~Feldmann, N.~Samardzic, A.~Krastev, S.~Devadas, R.~Dreslinski, C.~Peikert,
  and D.~Sanchez, ``{F1}: A fast and programmable accelerator for fully
  homomorphic encryption,'' in \emph{Proceedings of the 54th Annual IEEE/ACM
  International Symposium on Microarchitecture (MICRO)}, 2021, pp. 238--252.

\bibitem{im2024tfg}
N.~Im, H.~Yang, Y.~Eom, S.-C. Park, and H.~Yoo, ``Efficient twiddle factor
  generators for {NTT},'' \emph{Electronics}, vol.~13, no.~16, p. 3128, Aug.
  2024.

\bibitem{zaman2026lightweight}
M.~A. Zaman, M.~B. Khan, W.~Ahmad, A.~Khalid, and M.~O'Neill, ``A lightweight
  and hardware-efficient {NTT} {FPGA} accelerator for {FHE} applications,''
  \emph{IEEE Transactions on Circuits and Systems II: Express Briefs}, vol.~73,
  no.~1, pp. 78--82, Jan. 2026.

\bibitem{geng2024gsmdc}
Y.~Geng, X.~Hu, and Z.~Wang, ``{GS-MDC}: High-speed and area-efficient number
  theoretic transform design,'' \emph{IEEE Transactions on Circuits and Systems
  II: Express Briefs}, vol.~71, no.~12, pp. 4974--4978, Dec. 2024.

\bibitem{ye2022pipentt}
Z.~Ye, R.~C.~C. Cheung, and K.~Huang, ``{PipeNTT}: A pipelined number theoretic
  transform architecture,'' \emph{IEEE Transactions on Circuits and Systems II:
  Express Briefs}, vol.~69, no.~10, pp. 4068--4072, Oct. 2022.

\bibitem{krieger2024openntt}
F.~Krieger, F.~Hirner, A.~C. Mert, and S.~S. Roy, ``Invited paper:
  {OpenNTT}---an automated toolchain for compiling high-performance {NTT}
  accelerators in {FHE},'' in \emph{Proceedings of the IEEE/ACM International
  Conference on Computer-Aided Design (ICCAD)}, 2024, pp. 1--9.

\bibitem{hirner2023proteus}
\BIBentryALTinterwordspacing
F.~Hirner, A.~C. Mert, and S.~S. Roy, ``{PROTEUS}: A tool to generate pipelined
  number theoretic transform architectures for {FHE} and {ZKP} applications,''
  Cryptology ePrint Archive, Paper 2023/267, 2023, version of Feb. 25, 2023,
  Table 4. [Online]. Available:
  \url{https://eprint.iacr.org/archive/2023/267/1677328218.pdf}
\BIBentrySTDinterwordspacing

\bibitem{kocer2025sevenstep}
E.~Ko{\c c}er, S.~K{\i}rb{\i}y{\i}k, T.~Tosun, E.~Alaybeyo{\u g}lu, and
  E.~Sava{\c s}, ``{IO}-optimized design-time configurable negacyclic
  seven-step {NTT} architecture for {FHE} applications,'' in \emph{Proceedings
  of the Great Lakes Symposium on VLSI (GLSVLSI)}, 2025, pp. 14--21.

\bibitem{li2023integer}
Z.~Li, J.~Ren, G.~Du, Z.~Tu, X.~Wang, Y.~Yin, and Y.~Ouyang, ``An
  area-efficient large integer {NTT}-multiplier using discrete twiddle factor
  approach,'' \emph{IEEE Transactions on Circuits and Systems II: Express
  Briefs}, vol.~70, no.~2, pp. 751--755, Feb. 2023.

\bibitem{wang2023sam}
C.~Wang and M.~Gao, ``{SAM}: A scalable accelerator for number theoretic
  transform using multi-dimensional decomposition,'' in \emph{Proceedings of
  the IEEE/ACM International Conference on Computer-Aided Design (ICCAD)},
  2023, pp. 1--9.

\bibitem{mareta2024compact}
R.~Mareta and H.~Lee, ``Compact $2^{17}$ {NTT} architecture for fully
  homomorphic encryption,'' in \emph{Proceedings of the IEEE International
  Symposium on Circuits and Systems (ISCAS)}, 2024, pp. 1--5.

\end{thebibliography}
